\documentclass[12pt]{article}

\usepackage[a4paper, top=2.5cm, bottom=2.5cm, left=1.5cm,right=1.5cm]{geometry}
\usepackage{amsmath,amssymb,amsfonts,bm}
\usepackage{mathtools}
\usepackage[hidelinks]{hyperref}
\usepackage[authoryear]{natbib}
\usepackage{booktabs}
\usepackage{multirow}
\usepackage{graphicx}
\graphicspath{{figures/}}
\usepackage{setspace}
\usepackage{lineno}
\usepackage{authblk}

\newcommand{\E}{\mathbb{E}}
\newcommand{\Prb}{\mathbb{P}}

\title{A new model for spatial capture-recapture data with identification errors}
\author{Wei Zhang}
\affil{School of Mathematics and Statistics, University of Sydney, Sydney, NSW 2006, Australia}

\date{}

\begin{document}

\maketitle
\abstract{\noindent
Correct individual identification plays a key role in spatial capture-recapture (SCR) modelling. However, modern SCR data collection methods such as camera trapping, acoustic monitoring, and genetic sampling often involve identification errors in post-sampling data processing. Normal SCR models for such data can lead to highly biased estimates of abundance and other key demographic parameters, even at a low level of identification error. There are various mechanisms by which identification errors can be induced. In this paper, we consider a common type of error mechanism such that each error yields a ghost individual with only a single detection. Existing approaches handle such errors by deriving the likelihood for observed capture histories with at least two detections while discarding all singletons. While potentially losing some precision due to discarding data, this substantially reduces the bias of estimation for most model parameters compared to normal SCR models applied to the whole dataset. In this paper, we develop a new model termed SCR-$\alpha$ that explicitly accounts for the latent identification error process. The full likelihood of the model is obtained by deriving its probability generating function analytically, such that all observed data can be used for parameter estimation. We provide a theoretical justification for why the baseline detection parameter in the existing conditional approach is estimated with consistent negative bias when identification error exists. Simulation results demonstrate that SCR-$\alpha$ yields abundance estimates comparable to those obtained using the conditional approach under high-detection settings, while also estimating the correct identification probability. Both approaches exhibit moderate finite-sample bias when the data are sparse. We apply the SCR-$\alpha$ model to two SCR datasets on snow leopards collected in Mongolia.} \\
	

\section{Introduction}

Since its first use in \cite{efford2004density} and initial foundational developments by \cite{borchers2008seml} and \cite{royle2008hierarchical}, spatial capture-recapture (SCR) has become a very popular method in the past decade for estimating key population parameters, such as animal density and abundance, using capture-recapture data that record detection locations. There has been a large class of SCR models in the literature developed to meet specific practical needs, including data types, study designs, ecological realities, and computational complexities \citep[e.g.,][]{royle2013scrbook,borchers2016spatial,tourani2022review}. It is well-known that SCR data are subject to imperfect detection and most SCR models need to simultaneously estimate abundance and other parameters of interest. As a result, a crucial assumption for most SCR models is that each individual in the population can be uniquely and correctly identified using physical or natural tags, so that records of the same individual detected at different locations and times can be matched. There are some exceptions, such as spatial count models for completely unmarked populations with no individual identifications \citep{chandler2013spatially} and spatial mark-resight models \citep{sollmann2013spatial} for partially unmarked populations with only a portion of identifiable individuals.

In practice, individual identification can be error-prone, especially for modern SCR sampling methods such as camera trapping (photo identification), non-invasive genetic sampling, and passive acoustic monitoring \citep{stevenson2015acoustic}. For example, errors could easily occur when the quality of image, acoustic, or DNA samples is low or when automated matching is used \citep{johansson2020iderrors,choo2020bestpractices}. There are various mechanisms that can induce identification errors. A common type of identification error is splitting error, where a recapture is not recognised and matched to the right individual, but is regarded as a new individual captured for the first time \citep{johansson2020iderrors}. This can split a true capture history into multiple observed ones, creating one or more ``ghost" individuals with only one detection \citep{johansson2020iderrors,kodi2024ghostbusting}. This falsely increases the number of individuals detected and reduces the number of recaptures for some individuals in the observed SCR data. Thus, if not taken into account properly even a low level of identification error can result in significant overestimation of abundance or density using normal SCR models \citep{johansson2020iderrors,kodi2024ghostbusting}.

A conceptually convenient strategy for modelling splitting errors is to construct all possible true (latent) capture histories that could have generated the observed data, and then obtain the marginal likelihood by summing the complete data likelihood over all the possible true histories. This is the core idea of the so-called latent multinomial model $M_{t,\alpha}$ for non-spatial capture-recapture data \citep{link2010latent,yoshizaki2011modeling}. However, direct summation over all possible true histories can be computationally infeasible for general latent-history models. \cite{link2010latent} proposed Bayesian Markov chain Monte Carlo (MCMC) methods to sample the frequencies of latent histories for model $M_{t,\alpha}$, while \cite{yoshizaki2011modeling} adopted least squares, minimum chi-square, and conditional maximum likelihood approaches for the same model. Later \cite{zhang2019fast} proposed a fast maximum likelihood approach based on the saddlepoint approximation for the general class of latent multinomial models. \cite{mcclintock2014probit} extended model $M_{t,\alpha}$ by incorporating individual heterogeneity in detection and misidentification probabilities, and using probit regression techniques and tailored MCMC samplers. The model framework of $M_{t,\alpha}$ was also extended to investigate another type of identification error, i.e. misidentifications match existing detected individuals \citep{bonner2016extending,zhang2021maximum}.

The latent multinomial model framework can be naturally extended to SCR data involving splitting errors. However, the extra need to construct latent capture histories over all detectors in addition to capture occasions yields a much larger set of possible histories. This makes it even more challenging to fit the resulting model, especially considering that latent activity centres of individuals need to be marginalised or sampled for parameter estimation. To the best of our knowledge, explicit modelling of splitting errors in SCR data has not been thoroughly explored. There is some related work in the literature on latent-identity SCR models, including spatial partial identity models \citep{augustine2018spim,augustine2020gspim}, random-thinning SCR for unidentified encounters \citep{jimenez2021spatial}, and general latent-identity SCR models \citep{vandambates2024unknown}. These approaches model the uncertainty in the correspondence between detections and individuals using spatial information and/or other marks. Here we instead derive an explicit conditional singleton likelihood for the unique-ghost splitting mechanism.

Recently, \cite{kodi2024ghostbusting} proposed a new method, termed as SCR-2, to address splitting errors in SCR data, by conditioning the analysis on observed capture histories with at least 2 detections per individual. Given that splitting errors only result in ghost individuals with a single detection, observed individuals with at least 2 detections cannot be ghosts. SCR-2 avoids using singleton histories that may contain potential ghosts, and thus reduces the overestimation of abundance caused by splitting errors \citep{kodi2024ghostbusting}. An analogous truncation approach was proposed for acoustic SCR data to get rid of singleton false positives by conditioning on detections involving multiple sensors \citep{petersma2024ascr}. A similar approach was used before by \citet{morrison2011photocr} for photographic non-spatial capture-recapture data with misidentification. Conditioning on having multiple detections can greatly reduce the bias of parameter estimates, but it does not use any information in singletons data, which may reduce the precision of estimation \citep{morrison2011photocr,kodi2024ghostbusting}. More importantly, these conditional approaches do not yield any estimates of the identification error rate, which is a direct and useful reflection on the quality of the data.

In this paper, we develop a new model, SCR-$\alpha$, to explicitly model splitting errors in SCR data. The new model is named in the spirit of model $M_{t,\alpha}$ \citep{link2010latent}, where parameter $\alpha$ denotes the probability of correctly matching each detection to the right individual. The conditional likelihood of the singleton data given the multi-detection data is challenging to derive directly. Instead, we derive the conditional probability generating function analytically and then use it to recover the likelihood. The proposed SCR-$\alpha$ model avoids discarding singleton data as done by \cite{kodi2024ghostbusting} and \cite{petersma2024ascr}. The advantage of the new model is that it allows separate estimation of $\alpha$ and the baseline encounter rate $\lambda_0$, whereas SCR-2 estimates their product $\alpha\lambda_0$. Retaining singleton locations can additionally improve the precision of abundance estimation. For datasets with a large number of singletons, we consider a computationally simpler marginal likelihood using the total singleton count, ignoring singleton locations. The full SCR-$\alpha$ likelihood reduces to the normal SCR likelihood when $\alpha = 1$, and it becomes SCR-2 if only the likelihood for multi-detection data is used. We evaluate SCR-$\alpha$ through a comprehensive simulation study and a case study on two snow leopard SCR datasets collected in Mongolia \citep{SHARMA2024437}.

\section{Materials and Methods}

\subsection{Model development}

Suppose there are $N$ individuals indexed as $i=1,2,\ldots, N$ within spatial region $\bm{X} \subset \mathbb{R}^2$. Each individual $i$ has an activity centre (AC) $\bm{s}_i \in \bm{X}$ around which the individual moves. An appropriate spatial distribution for all the ACs is needed. Here we use a nonhomogeneous Poisson process (NHPP) with intensity function $D(\bm{s}; \bm{\phi})$, where $\bm{\phi}$ is a vector of density parameters. Under the NHPP model, $N$ is random with expected abundance $E[N]=\int_{\bm{X}}D(\bm{s};\bm{\phi})d\bm{s}$. We assume nonnegative measurable intensities, finite positive expected abundance, and finite encounter means. After $\bm{\phi}$ is estimated from the model, the expected abundance is estimated by $\widehat{E[N]} = \int_{\bm{X}} D(\bm{s}; \hat{\bm{\phi}}) d\bm{s}$, which can be obtained using numerical integration via a discretisation of the domain $\bm{X}$. This estimand is distinct from the realised population size $N$. For notation convenience, hereafter we will use $D(\bm{s})$ to replace $D(\bm{s}; \bm{\phi})$ and similarly we will drop the list of model parameters involved in functions after initial definition.

There are $J$ detectors $j=1, \ldots, J$ located at $\bm{x}_1, \dots, \bm{x}_J$, which take samples on $T$ occasions $t=1,\ldots,T$. For individual $i$, the encounter rate at detector $j$ on occasion $t$ is $\lambda_{ijt}(\bm{s}_i; \bm{\theta}),$ where $\bm{\theta}$ is a vector of detection parameters. A common choice is $\lambda_{ijt}(\bm{s}_i) = \lambda_0 \exp\left\{-\frac{d^2(\bm{s}_i, \bm{x}_j)}{2\sigma^2}\right\}$, where $d(\bm{s}_i, \bm{x}_j)$ denotes the distance between $\bm{s}_i$ and $\bm{x}_j$ and here $\bm{\theta} = (\lambda_0, \sigma)$. For convenience, hereafter we index the $\kappa =JT$ detector--occasion combinations by $k=1,\ldots,\kappa$. Then we have $\lambda_{ijt} = \lambda_{ik}$.

Depending on the sampling method, the detection data type can be varying from binary, count, to exact encounter times data. Here we consider count data modelled by Poisson distributions. Conditional on $\bm{s}_i$, the true encounter counts for individual $i$ over different detectors and occasions follow
\begin{equation}
	\label{eq:truePoisCounts}
	y^{\mathrm{true}}_{ik}\mid \bm{s}_i \sim \mathrm{Poisson}(\lambda_{ik}(\bm{s}_i)),
\end{equation}
which are conditionally independent for $k=1,\ldots,\kappa $ and across individuals, given their respective ACs. The independence assumption yields that the true total count $y^{\mathrm{true}}_{i\cdot} = \sum_{k}y^{\mathrm{true}}_{ik}$ for individual $i$ satisfies
\begin{equation}
	y^{\mathrm{true}}_{i\cdot} \mid \bm{s}_i \sim \mathrm{Poisson}(\lambda_{i\cdot}(\bm{s}_i)),
\end{equation}
where
\begin{equation}
	\label{eq:meanTotalDet}
	\lambda_{i\cdot}(\bm{s}_i) = \sum_{k=1}^\kappa \lambda_{ik}(\bm{s}_i).
\end{equation}
Note that we consider the ``true" counts here because they may not be completely observed due to misidentification we discuss below.

Now we consider the splitting error mechanism as considered by \cite{kodi2024ghostbusting}. Each true detection event can have one of two possible outcomes: (1) being correctly attributed to the true generating individual with probability $\alpha$; (2) being misidentified with probability $1-\alpha$, and assigned a new unique ID. The uniqueness assumption indicates that any ghost individual has exactly one detection in the observed data. However, having a single detection does not necessarily mean that the individual is a ghost.

For the true Poisson counts $y_{ik}^{\mathrm{true}}$ in (\ref{eq:truePoisCounts}), under the splitting error process we have a standard thinning decomposition of $y_{ik}^{\mathrm{true}}$ into correct identification (ID) and ghost counts:
\begin{equation}
	\label{eq:thinPois}
	\begin{aligned}
	y^{\mathrm{ID}}_{ik}\mid \bm{s}_i &\sim \mathrm{Poisson}(\alpha\,\lambda_{ik}(\bm{s}_i))\\
	y^{\mathrm{ghost}}_{ik}\mid \bm{s}_i &\sim \mathrm{Poisson}((1-\alpha)\,\lambda_{ik}(\bm{s}_i)),
\end{aligned}
\end{equation}
which are independent over $k=1,\ldots,\kappa$ and between the two components given $\bm{s}_i$. Then we have
\begin{equation}
	y^{\mathrm{true}}_{ik}=y^{\mathrm{ID}}_{ik}+y^{\mathrm{ghost}}_{ik},
\end{equation}
and the mean total number of correctly identified detections for individual $i$ over all detectors and occasions is
\begin{equation}
	\label{eq:meanCorrectID}
\lambda^{\mathrm{ID}}_{i\cdot}(\bm{s}_i) = \alpha\,\lambda_{i\cdot}(\bm{s}_i).
\end{equation}

The observed data consist of observed IDs and their encounter histories. Under the splitting error mechanism considered here, any observed ID with more than one detection must correspond to a true individual since identification errors are assumed to not repeat. Observed singletons are a mixture of (i) true individuals with exactly one correctly identified detection, and (ii) ghost IDs generated by misidentification. Accordingly, we split the observed data into: (1) a set of histories for $n^{(2)}$ individuals with at least 2 detections: $\bm{y}^{(2)}=(\bm y_1,\ldots,\bm y_{n^{(2)}}),$ where $\bm{y}_i=(y_{i1}, \ldots, y_{i\kappa})$ and $y_{i\cdot}=\sum_{k=1}^\kappa y_{ik}\ge2$; and (2) $\bm{z} = \left(z_1, \ldots, z_\kappa \right)$, where $z_{k}$ denotes the number of observed IDs with exactly one detection in cell $k=1\ldots, \kappa $. We define $z_\cdot=\sum_{k=1}^\kappa z_{k}$ to be the total number of observed singletons. Below we derive the joint distribution of $\bm z$ conditional on $\bm y^{(2)}$, and its marginal distribution for $z_\cdot$.

\subsection{Likelihood of multi-detection data}

We derive the likelihood for observed data $\bm{y}^{(2)}$ and the conditional likelihood for $\bm{z}$ given $\bm{y}^{(2)}$ below. The derivation of the likelihood for $\bm{y}^{(2)}$ is similar to that of \cite{kodi2024ghostbusting} but we explicitly consider the error process into the derivation.

For individual $i$, the total number $y^{\mathrm{ID}}_{i\cdot}$ of correctly identified detections is
\begin{equation}
\label{eq:yID}
y^{\mathrm{ID}}_{i\cdot} \mid \bm{s}_i \sim \mathrm{Poisson}(\lambda^{\mathrm{ID}}_{i\cdot}(\bm{s}_i)),
\end{equation}
where $\lambda_{i\cdot}^{\mathrm{ID}}(\bm{s}_i)$ is given in (\ref{eq:meanCorrectID}).
Thus, the probability of being observed with at least two correct identifications for individual $i$ is
\begin{equation}
\label{eq:p2}
\begin{aligned}
	p^{(2)}_{i\cdot}(\bm{s}_i; \bm{\theta},\alpha) &= \mathbb{P}\bigl(y^{\mathrm{ID}}_{i\cdot} \ge2 \mid \bm{s}_i \bigr) \\
	&= 1 - \Prb(y^{\mathrm{ID}}_{i\cdot} =0\mid \bm{s}_i)-\Prb(y^{\mathrm{ID}}_{i\cdot}=1\mid \bm{s}_i) \\
	&= 1 - \left\{1+\alpha\lambda_{i\cdot}(\bm{s}_i)\right\}\exp\{-\alpha\lambda_{i\cdot}(\bm{s}_i)\}.\\
\end{aligned}
\end{equation}

Since a NHPP is used for the distribution of individual ACs, considering multi-detections here is equivalent to thinning the NHPP, which yields another NHPP with intensity $D(\bm s_i)p^{(2)}_{i\cdot}(\bm{s}_i)$. It follows that, $n^{(2)}$, the number of individuals with at least two detections is:
\begin{equation}
n^{(2)} \sim \mathrm{Poisson}(\Lambda^{(2)}),
\end{equation}
where
\begin{equation}
\Lambda^{(2)}(\bm{\phi}, \bm{\theta},\alpha)=\int_{\bm{X}} D(\bm{s}_i)p^{(2)}_{i\cdot}(\bm{s}_i)d\bm{s}_i
\label{eq:Lambda2}
\end{equation}
gives the expected number of individuals with at least two detections. It is straightforward that
\begin{equation}
\label{eq:n2Pois}
 \mathbb{P}(n^{(2)}; \bm{\phi}, \bm{\theta}, \alpha) = \frac{e^{-\Lambda^{(2)}} \{\Lambda^{(2)}\}^{n^{(2)}}}{n^{(2)}!}.
\end{equation}
We should also note that $\Lambda^{(2)}$ is the sum of all individual contributions from all possible capture histories $\bm{y}_i$ with total $y_{i\cdot} \geq 2$:
\begin{equation}
	\label{eq:Lambda2-2}
	\Lambda^{(2)} = \sum_{\bm{y}_i: y_{i\cdot} \geq 2} \int_{\bm{X}} D(\bm{s}_i)\mathbb{P}(\bm{y}_i\mid \bm{s}_i) d\bm{s}_i.
\end{equation}
It follows that $\mathbb{P}(\bm{y}_i \mid n^{(2)}) = \int_{\bm{X}}D(\bm{s}_i) \mathbb{P}(\bm{y}_i \mid \bm{s}_i)d\bm{s}_i/\Lambda^{(2)}$. Given the independence between the $n^{(2)}$ individuals, we have
\begin{equation}
	\label{eq:omega|n2}
	\mathbb{P}(\bm{y}^{(2)} \mid n^{(2)}; \bm{\phi}, \bm{\theta}, \alpha) = \prod_{i=1}^{n^{(2)}} \mathbb{P}(\bm{y}_i \mid n^{(2)})= \prod_{i=1}^{n^{(2)}} \frac{\int_{\bm{X}}D(\bm{s}_i) \mathbb{P}(\bm{y}_i \mid \bm{s}_i)d\bm{s}_i}{\Lambda^{(2)}}.
\end{equation}
From (\ref{eq:thinPois}), it is straightforward that
\begin{equation}
	\label{eq:proby|s}
\mathbb{P}(\bm{y}_i\mid \bm{s}_i)=\prod_{k=1}^\kappa
\mathbb{P}\left(y_{ik}; \alpha\lambda_{ik}(\bm{s}_i)\right).
\end{equation}
Combining (\ref{eq:n2Pois}), (\ref{eq:omega|n2}), and (\ref{eq:proby|s}), we have the likelihood for multi-detections data $\bm{y}^{(2)}$:
\begin{equation}
	\begin{aligned}
L_{2}(\bm{\phi}, \bm{\theta},\alpha \mid \bm{y}^{(2)},n^{(2)})
& = 	\mathbb{P}(\bm{y}^{(2)} \mid n^{(2)}; \bm{\phi}, \bm{\theta}, \alpha) \times \mathbb{P}(n^{(2)}; \bm{\phi}, \bm{\theta}, \alpha) \\
& = \frac{e^{-\Lambda^{(2)}}}{n^{(2)}!}
\prod_{i=1}^{n^{(2)}} \int_{\bm{X}}
D(\bm{s}_i)\,
\prod_{k=1}^\kappa
\mathbb{P}\left(y_{ik}; \alpha\lambda_{ik}(\bm{s}_i)\right) d\bm{s}_i.
\label{eq:Lge2}
	\end{aligned}
\end{equation}

\subsection{Conditional likelihood of singleton data}
\label{sec:condL}
Let $\bm{Z}$ denote the $\kappa$-dimensional random vector for the observed singletons data $\bm{z}$. We can write $\bm{Z}$ as $\bm{Z} = \bm{Z}_0 + \bm{Z}_1 + \bm{Z}_2,$ where $\bm{Z}_0, \bm{Z}_1$, and $ \bm{Z}_2$ denote three $\kappa$-vectors of numbers of singleton IDs generated by individuals with 0, 1, or $\geq 2$ correct detections. Note that $\bm{Z}_0$ and $\bm{Z}_2$ contain ghost singletons only, and $\bm{Z}_1$ contains both ghost and genuine singletons. Also, $\bm{Z}_0$ and $\bm{Z}_1$ are independent of $\bm{Y}^{(2)}$ (the multi-detection data vector), while $\bm{Z}_2$ is not due to the shared generating individuals. Thus, $\bm{Z}$ is not independent of $\bm{Y}^{(2)}$, and we need to derive the conditional probability $\mathbb{P}(\bm Z = \bm{z} \mid \bm{Y}^{(2)} = \bm{y}^{(2)})$. This is challenging; however, it is easier to derive the conditional probability generating function (PGF) of $\bm{Z}$ given $\bm{Y}^{(2)} = \bm{y}^{(2)}$, which by definition is $G_{\bm Z}(\bm{u} \mid \bm{y}^{(2)})=\E\left[u_1^{Z_1}u_2^{Z_2}\cdots u_\kappa^{Z_\kappa} \mid \bm{Y}^{(2)}=\bm{y}^{(2)}\right]$ with $\bm u = \left(u_1, \cdots, u_\kappa\right)\in[0,1]^\kappa$. For fixed model parameters, $\bm{Z}_0, \bm{Z}_1,$ and $\bm{Z}_2$ are conditionally independent given $\bm{Y}^{(2)} = \bm{y}^{(2)}$, so we have
\begin{equation}
	G_{\bm Z}(\bm{u} \mid \bm{y}^{(2)}) = G_0(\bm{u}) G_1(\bm{u}) G_2(\bm{u} \mid \bm{y}^{(2)}),
\label{eq:pgf-group-product}
\end{equation}
where $G_0, G_1,$ and $G_2$ denote the PGFs of $\bm Z_0, \bm Z_1,$ and $\bm Z_2$. For notation clarity, hereafter we drop the dependence on $\bm{y}^{(2)}$ where necessary. After $G_{\bm Z}(\bm u)$ is obtained, $\Prb(\bm Z = \bm z\mid \bm{Y}^{(2)} = \bm y^{(2)})$ is the coefficient of $\prod_{k=1}^\kappa u_k^{z_k}$ in it.

 Using (\ref{eq:yID}), the probabilities that an individual with AC location $\bm s_i$ has no correctly identified detections or has a single correctly identified detection in cell $k$ are, respectively,
\begin{equation}
p_{i\cdot}^{(0)}(\bm s_i)=\exp\{-\alpha \lambda_{i\cdot}(\bm s_i)\},\qquad
p_{i\cdot}^{(1k)}(\bm s_i)= \alpha \lambda_{ik}(\bm s_i) \exp\{-\alpha \lambda_{i\cdot}(\bm s_i)\}.
\label{eq:p0pk}
\end{equation}
It follows that individuals with no correctly identified detections form a NHPP with intensity $D(\bm s_i) p_{i\cdot}^{(0)}(\bm s_i)$. Similarly, individuals with a single correct detection in cell $k$ form a NHPP with intensity $D(\bm s_i) p_{i\cdot}^{(1k)}(\bm s_i)$ for $k=1,\ldots,\kappa$. These NHPPs are independent and also independent of the NHPP for individuals with at least two correct detections. These results follow by independently marking the population process by each individual's number of correctly identified detections \citep[Theorems~5.6 and 5.8]{last2017poisson}.

Now we derive the PGFs $G_0$ and $G_1$. From (\ref{eq:thinPois}), the number of ghost IDs in cell $k$ generated by individual $i$ is $y_{ik}^{\text{ghost}} \mid \bm s_i \sim \mathrm{Poisson}((1-\alpha)\lambda_{ik}(\bm s_i))$. The PGF of a Poisson distribution is known, and $y_{ik}^{\text{ghost}}$ are independent for $k=1,\ldots, \kappa$ given $\bm s_i$. Thus, the PGF of ghost IDs generated by one individual in all the $\kappa $ cells is the product of $\kappa$ one-dimensional Poisson PGFs:
\begin{equation}
	\label{eqn:pgf_1animal_ghost}
	H_{\bm s_i}(\bm u) = \exp\left\{\sum_{k=1}^{\kappa} (1-\alpha) \lambda_{ik}(\bm s_i)(u_k - 1)\right\}.
\end{equation}

Note that \eqref{eqn:pgf_1animal_ghost} is the PGF of the ghost counts generated by a single individual, conditional on its AC $\bm s_i$. To obtain the corresponding population-level PGF, we need to marginalise over the unknown AC locations and combine the contributions of all individuals, accounting for the random
number of individuals. For a NHPP with intensity $\nu(\bm s)$, suppose an individual at $\bm s$ contributes to the vector of singleton counts with PGF $M_{\bm s}(\bm u)$, independently across individuals given their ACs. Let $v=\int_{\bm X}\nu(\bm s)\,d\bm s$, where $0<v<\infty$. Given $m$ animals, the $m$ ACs are independent each with density $\nu(\bm s)/v$ (i.e. a binomial point process; \citealp[Proposition~3.8]{last2017poisson}). Thus, after averaging over their unknown ACs, the combined contribution of the $m$ individuals has PGF $\left(\frac{1}{v}\int_{\bm X}\nu(\bm s)M_{\bm s}(\bm u)\,d\bm s\right)^m$. Averaging over the unknown number $m \sim \mathrm{Poisson}(v)$ then gives $\exp\left[\int_{\bm X}\nu(\bm s)\{M_{\bm s}(\bm u)-1\}\,d\bm s\right]$.

Using the general result derived above, the marginalised PGF of $\bm{Z}_0$ is
\begin{equation}
\label{eqn:pgf_Z_0}
G_0(\bm u)=\exp\left[\int_{\bm X}D(\bm s_i)p_{i\cdot}^{(0)}(\bm s_i)
	\{H_{\bm s_i}(\bm u)-1\}\,d\bm s_i\right].
\end{equation}
An individual with exactly one correct detection in cell $k$ contributes one genuine singleton there, in addition to any ghosts. Given its AC, the ghost counts are independent of the correct counts, so conditioning on this sole correct detection does not change $H_{\bm s_i}(\bm u)$. Adding the genuine singleton increases the count in cell $k$ by one, which multiplies the PGF by $u_k$. Applying the NHPP PGF marginalisation result with $M_{\bm s_i}(\bm u)=u_kH_{\bm s_i}(\bm u)$, and multiplying over the $\kappa$ independent groups of individuals classified by the cell of their sole correct detection, yields the marginalised PGF of $\bm Z_1$:
\begin{equation}
\label{eqn:pgf_Z_1}
G_1(\bm u)=\exp\left[\int_{\bm X}D(\bm s_i)
	\sum_{k=1}^\kappa p_{i\cdot}^{(1k)}(\bm s_i)\{u_kH_{\bm s_i}(\bm u)-1\}\,d\bm s_i\right].
\end{equation}

We next derive $G_2(\bm u \mid \bm y^{(2)})$, the conditional PGF of ghosts generated by the observed multi-detection individuals. For individual $i=1,\ldots, n^{(2)}$ with observed history $\bm y_i$, the probability $p_{\bm y_i}(\bm s_i)$ of its correct history given its AC is given in (\ref{eq:proby|s}). $\bm s_i$ is unknown, but the observed history provides information about its location. The intensity of individuals at $\bm s_i$ with capture history $\bm y_i$ is $D(\bm s_i)p_{\bm y_i}(\bm s_i)$. Normalising this intensity gives the conditional density of $\bm s_i$ given $\bm y_i$: $D(\bm s_i)p_{\bm y_i}(\bm s_i)/ \int_{\bm X}D(\bm s_i)p_{\bm y_i}(\bm s_i)\,d\bm s_i$. Then averaging $H_{\bm s_i}(\bm u)$ over this density gives the conditional PGF for individual $i$:
\begin{equation}
\label{eqn:pgf_Z_2_single}
R_i(\bm u\mid\bm y_i)=
\frac{\int_{\bm X}D(\bm s_i)p_{\bm y_i}(\bm s_i)H_{\bm s_i}(\bm u)\,d\bm s_i}
{\int_{\bm X}D(\bm s_i)p_{\bm y_i}(\bm s_i)\,d\bm s_i}.
\end{equation}
Since an individual with at least two correct detections contributes no genuine singletons, $R_i$ describes its entire singleton contribution. Conditional on their respective histories, the observed individuals contribute independently to ghost generations, so
\begin{equation}
\label{eqn:pgf_Z_2}
G_2(\bm u\mid\bm y^{(2)})
=\prod_{i=1}^{n^{(2)}}R_i(\bm u\mid\bm y_i).
\end{equation}

Finally, combining (\ref{eqn:pgf_Z_0}), (\ref{eqn:pgf_Z_1}), and (\ref{eqn:pgf_Z_2}) yields the marginalised conditional PGF $G_{\bm Z}(\bm u \mid \bm y^{(2)})$ as specified in (\ref{eq:pgf-group-product}). The conditional probability of the observed singletons vector $\bm z$ given $\bm{Y}^{(2)} = \bm{y}^{(2)}$ is
\begin{equation}
\Prb(\bm Z=\bm z\mid\bm Y^{(2)}=\bm y^{(2)})
=[\bm u^{\bm z}]G_{\bm{Z}}(\bm u\mid\bm y^{(2)}),
\label{eq:singleton-coefficient}
\end{equation}
where $[\bm u^{\bm z}]$ denotes the coefficient of $\prod_k u_k^{z_k}$. The full likelihood is

\begin{equation}
L(\bm\phi,\bm\theta,\alpha)
=L_2(\bm\phi,\bm\theta,\alpha\mid\bm y^{(2)},n^{(2)})\times
[\bm u^{\bm z}]G_{\bm Z}(\bm u\mid\bm y^{(2)}).
\label{eq:fullDetectorL}
\end{equation}

The coefficient in \eqref{eq:fullDetectorL} is evaluated using standard multivariate Taylor series recurrences and Cauchy products \citep[Sections~3.1--3.3]{neidinger2013recurrences}. The coefficients of the exponential factor $G_0(\bm u)G_1(\bm u)$ are computed recursively and then convolved with those of the observed-individual factors $R_i$. The model specific coefficient formulas and computational details are given in Appendix~\ref{app:detector-coefficients}.

\subsection{Reduced likelihood using the total singleton count}

The multivariate coefficient array becomes large when singletons occur in many cells and thus likelihood evaluation becomes computationally expensive. A computationally simpler alternative is to retain only the total number of singleton IDs, $Z_\cdot=\sum_{k=1}^\kappa Z_k$. Setting $u_k=u$ for every $k$ in $G_{\bm Z}$ gives the marginalised conditional PGF of this total: $G_{Z_\cdot}(u\mid\bm y^{(2)})
=G_{\bm Z}((u,\ldots,u)\mid\bm y^{(2)}).$ This makes each monomial $\prod_k u_k^{z_k}$ become $u^{z_{\cdot}}$, so its coefficient sums probabilities of all singleton patterns with the same total. It does not require independence between cells.

For an individual with AC $\bm s_i$, we define
\begin{equation}
\begin{aligned}
H_{\bm s_i \cdot}(u)
&=H_{\bm s_i}(u,\ldots,u)
=\exp\{B(\bm s_i)(u-1)\},\\
p_{i\cdot}^{(1)}(\bm s_i)
&=\sum_{k=1}^\kappa p_{i\cdot}^{(1k)}(\bm s_i)
=A(\bm s_i)e^{-A(\bm s_i)},
\end{aligned}
\label{eq:singleton-total-components}
\end{equation}
where $A(\bm s_i) = \alpha \lambda_{i\cdot}(\bm s_i)$ is the mean total number of correct detections, $B(\bm s_i)=(1-\alpha)\lambda_{i\cdot}(\bm s_i)$ is its mean total ghost count, and $p_{i\cdot}^{(1)}$ is the probability of having only one correct detection.
We also define $p_{i\cdot}^{(\leq 1)}(\bm s_i)=p_{i\cdot}^{(0)}(\bm s_i)+ p_{i\cdot}^{(1)}(\bm s_i)$ to be the probability of having at most one correct detection across all the $\kappa$ cells for an individual with AC $\bm s_i$. Applying the substitution to the three PGFs in Section~\ref{sec:condL} gives

\begin{align}
G_{Z_\cdot}(u\mid\bm y^{(2)})
={}&\exp\left[\int_{\bm X}D(\bm s_i)
\left\{H_{\bm s_i \cdot}(u)
\left[p_{i\cdot}^{(0)}(\bm s_i)+p_{i\cdot}^{(1)}(\bm s_i)u\right]
-p_{i\cdot}^{(\leq1)}(\bm s_i)\right\}d\bm s_i\right]\nonumber\\
&\times\prod_{i=1}^{n^{(2)}}
\frac{\int_{\bm X}D(\bm s_i)p_{\bm y_i}(\bm s_i)H_{\bm s_i \cdot}(u)\,d\bm s_i}
{\int_{\bm X}D(\bm s_i)p_{\bm y_i}(\bm s_i)\,d\bm s_i}.
\label{eq:totalPGF}
\end{align}

The reduced SCR-$\alpha$ likelihood for the observed data $(\bm y^{(2)},z_\cdot)$ is therefore

\begin{equation}
L_{\mathrm{total}}(\bm\phi,\bm\theta,\alpha)
=L_2(\bm\phi,\bm\theta,\alpha\mid\bm y^{(2)},n^{(2)})
[u^{z_\cdot}]G_{Z_\cdot}(u\mid\bm y^{(2)}).
\label{eq:fullL}
\end{equation}

The coefficient in \eqref{eq:fullL} is evaluated using standard univariate exponential series recurrences and Cauchy products \citep[Sections~2.1 and 2.3]{neidinger2013recurrences}. As in Section~\ref{sec:condL}, the coefficients of the exponential factor are computed recursively and combined with those of the observed individual factors. The model specific coefficients and calculation are detailed in Appendix~\ref{app:total-coefficients}.

 \subsection{Connections with SCR and SCR-2}

The SCR-$\alpha$ model can be seen as a more general framework including both SCR and SCR-2 as special cases. When $\alpha = 1$, the full likelihood developed here reduces to the normal SCR likelihood. More specifically, given $\alpha=1$, the mean number of ghost singletons produced by an individual, $B(\bm s)$, is 0. Then SCR-$\alpha$ just separately considers the likelihoods of multi-detection and singleton data. The reduced total-count likelihood in (\ref{eq:fullL}) instead reduces to the ordinary SCR likelihood with singleton locations marginalised.

For the SCR-2 method of \cite{kodi2024ghostbusting}, $L_2$ as shown in (\ref{eq:Lge2}) is used, but with fixed $\alpha=1$. That means in theory SCR-2 needs the true multi-detection data, i.e. the true capture histories with at least two detections. However, these data are not observable due to misidentification, and the data used in SCR-2 are those after dropping ghosts, which are smaller than the data needed, i.e., fewer encounters for some individuals and potentially fewer individuals detected with multiple detections. That means, for the data observed, $\alpha$ should be retained as a parameter in the framework. However, identifiability is an issue. It is not difficult to see that when $\lambda_{ijt} = \lambda_0 \exp\left\{ -\frac{d^2(\bm{s}_i, \bm{x}_j)}{2\sigma^2}\right\}$ or other kernels with a multiplicative baseline parameter are used for modelling detection, $\alpha$ always appears together with $\lambda_0$ or other baseline parameter as a product $\alpha \lambda_0$. More specifically, $\alpha$ is tied with $\lambda_0$ directly in (\ref{eq:proby|s}) and indirectly in (\ref{eq:Lambda2}) via (\ref{eq:p2}), which are components of the likelihood $L_2$ in (\ref{eq:Lge2}). This indicates that the two parameters are confounded and the estimate of $\lambda_0$ in SCR-2 is essentially the estimate of $\alpha \lambda_0$. Thus, when $\alpha < 1$, the SCR-2 estimator of $\lambda_0$ tends to be consistently negatively biased, which can be seen from the simulation studies of \cite{kodi2024ghostbusting} and this paper.

 \cite{kodi2024ghostbusting} developed the more general SCR-$K$ method, retaining only observed histories with a minimum of $K$ detections. The singleton likelihood derived in this paper can be adapted to this truncation by defining $p_{i\cdot}^{(< K)}(\bm s_i)=\Prb\{y^{\mathrm{ID}}_\cdot<K\mid\bm s_i\}$, replacing $p_{i\cdot}^{(0)}+p_{i\cdot}^{(1)}u$ in \eqref{eq:totalPGF} by $p_{i\cdot}^{(<K)}+p_{i\cdot}^{(1)}(u-1)$, and replacing the subtracted $p_{i\cdot}^{(\leq1)}$ by $p_{i\cdot}^{(<K)}$. Its inclusion probability is $1-p_{i\cdot}^{(<K)}$, replacing $p_{i\cdot}^{(2)}$ in the corresponding multi-detection likelihood. However, under the splitting error mechanism considered here, every history with two or more detections represents a true individual. Thus, discarding histories with totals $2,\ldots,K-1$ where $K > 2$ is therefore unnecessary for identification errors alone, unless some other reason exists.

 \subsection{Simulations}

We evaluated the performance of the proposed SCR-$\alpha$ model via a simulation study. To make a transparent comparison with the SCR-2 method, we largely followed the settings used by \cite{kodi2024ghostbusting}. The spatial region $\bm{X}$ was a 4200m$\times$4200m square divided into a $64 \times 64$ square grid. A spatially correlated covariate was generated by a Cholesky transformation of independent Uniform$(-1.5,1.5)$ variates, using an exponential correlation kernel with scale equal to ten grid spacings. 25 traps were placed in a grid layout with a spacing of 450m at the central part of the region $\bm{X}$.

The density function $D(\bm{s})$ of the NHPP was modelled through a log-linear function $D(\bm{s}) = D_0\exp\left(\beta_1 x_{\bm{s}}\right)$ of the covariate, where $D_0$ is baseline density in animals per hectare and $\beta_1$ is a regression coefficient, and $x_{\bm{s}}$ is the covariate value at location $\bm{s}$. The covariate value is constant within each grid cell. $\beta_1 = 0.1$ was used for all simulations and different values of $D_0 = 0.03$ and $0.06$ were explored, yielding different levels (low and high) of abundance. The half-normal encounter rate function was used for detection: $\lambda_j(\bm{s}_i) = \lambda_0 \exp\left(-\frac{d_{ij}^2}{2\sigma^2}\right)$, where $\sigma = 300$ m was used for all simulations, while $\lambda_0 = 1$ and $\lambda_0 = 2$ were used to give low and high encounter rates. The probability $\alpha$ of correctly identifying a single detection was chosen from the set $\{1, 0.9, 0.8, 0.7\}$. For each combination of $D_0 \in \{0.03, 0.06\}$ and $\lambda_0 \in \{1, 2\}$, we generated 100 datasets using $\alpha = 1$ (i.e. no misidentification) and then for each dataset ghosts were incorporated using each $\alpha \in \{0.9, 0.8, 0.7\}$. In total, there were 1600 observed datasets generated, including the 400 without misidentification. Three models were fitted to each dataset: the normal SCR model fitted via the \texttt{secr} package \citep{secr}, SCR-2 \citep{kodi2024ghostbusting}, and SCR-$\alpha$ using the total-singleton likelihood in (\ref{eq:fullL}).

We also evaluated the robustness of SCR-$\alpha$ and SCR-2 to individual heterogeneity. In the setting of $D_0=0.03$ and $\lambda_0=2$, for each detected individual $i$ we independently generated \(\alpha_i\sim\mathrm{Beta}(8,2)\), giving a mean correct identification probability of 0.8. Each encounter for the individual was independently assigned to the correct identity with probability \(\alpha_i\), and otherwise assigned a new unique ghost identity. We generated 100 observed datasets and fitted the SCR-$\alpha$ model with a constant $\alpha$ and SCR-2.

Simulation performance was summarised using relative bias (RB), the natural logarithm of mean squared error (logMSE), and nominal 95\% confidence interval (CI) coverage.

 \subsection{Real data example}

We applied the SCR-$\alpha$ model to two SCR datasets on snow leopards that were collected in two sites of Mongolia: Munkhkhairkhan and Tost. The data were analysed before using the SCR-2 method by \cite{kodi2024ghostbusting}. The datasets were collected as part of the PAWS (Population Assessment of the World's Snow leopards) multinational programme \citep{SHARMA2024437}.

The sampling was conducted from May to September 2017 in Munkhkhairkhan and September 2019 to January 2020 in Tost. There were 102 traps used within an area of 9841km$^2$ in Munkhkhairkhan and 40 traps in 1902km$^2$ in Tost. Each spatial region was discretised into a polygon mask consisting of square grid cells of area 1km$^2$. Estimated occupancy probability within each grid cell obtained by \cite{bayandonoi2021} was used as a covariate for modelling the intensity function of the NHPP for population density. For interested readers, the survey regions were visualised and presented in \cite{kodi2024ghostbusting}. In total, there were 54 detections from 19 observed individuals in the Munkhkhairkhan dataset, and 8 observed individuals were detected once. For the Tost dataset, 22 observed individuals were detected 177 times in total, and 3 observed individuals were detected once.

Because all eight singletons in Munkhkhairkhan and all three singletons in Tost occurred at distinct detectors, their detector-resolved coefficient arrays contained only $2^8=256$ and $2^3=8$ states, respectively. This makes the full likelihood approach computationally feasible, and therefore we used the full likelihood (\ref{eq:fullDetectorL}) for the primary analyses. We also fitted the model using the reduced likelihood \eqref{eq:fullL} for comparison.

\section{Results}
\subsection{Simulations}

\begin{figure}
	\centering
	\includegraphics[width=\textwidth]{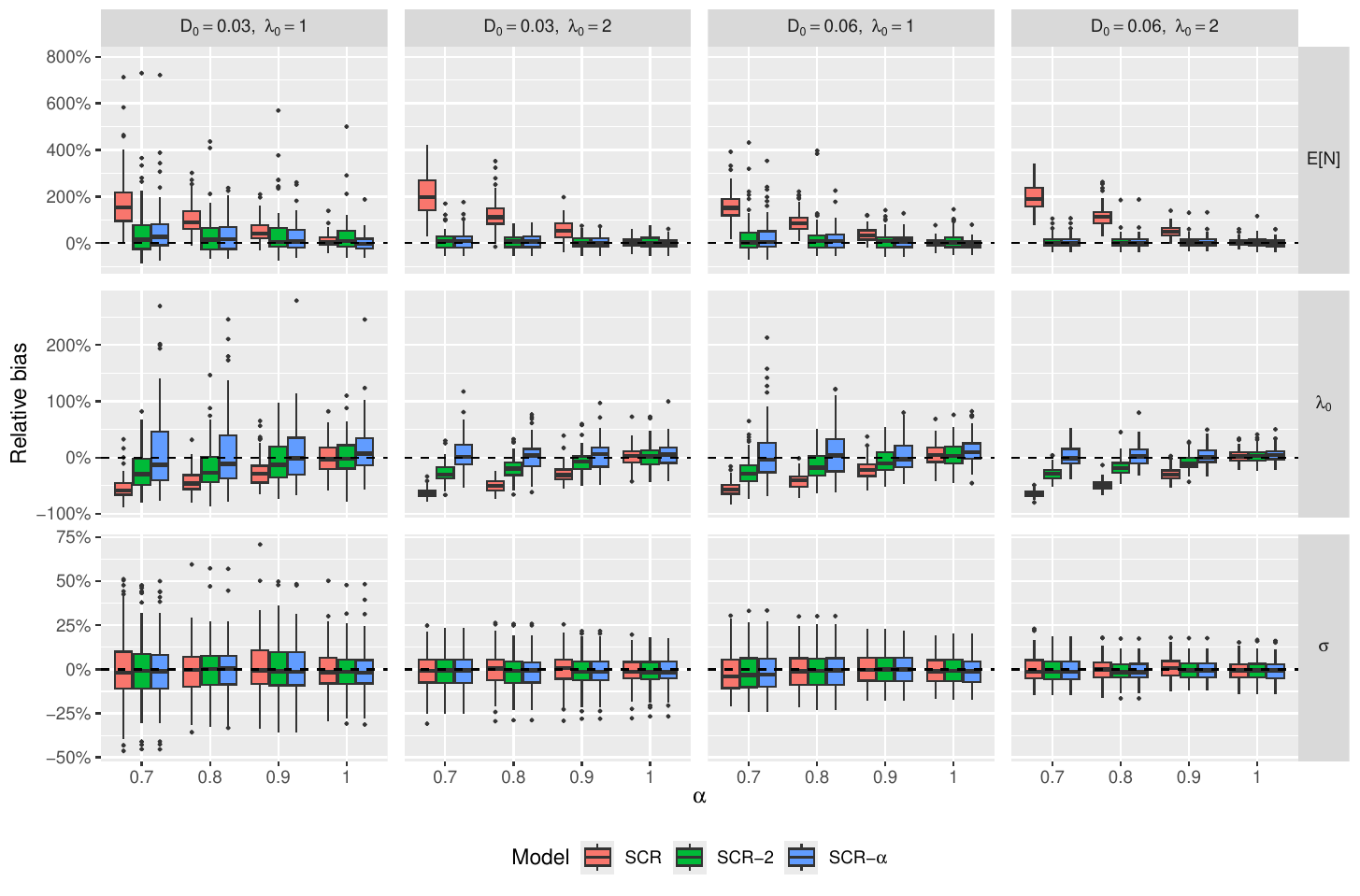}
	\caption{Boxplots of RB for $E[N]$, $\lambda_0$ and $\sigma$ from SCR, SCR-2 and SCR-$\alpha$ models. For each parameter setting ($D_0, \lambda_0, \alpha$) shown in the plot, $\sigma$ was fixed at 300 and 100 datasets were simulated. SCR-$\alpha$ was fitted using the total-singleton likelihood. The results of $\lambda_0$ for SCR-2 are measured against $\lambda_0$, not $\alpha \lambda_0$. }
	\label{fig:rb}
\end{figure}

Fig. \ref{fig:rb} presents boxplots of RB for the estimates of $E[N], \lambda_0, $ and $\sigma$ from the simulation study. Both SCR-2 and SCR-$\alpha$ reduced the bias in estimates of $E[N]$, but were not always unbiased. For settings with $\alpha<1$, high-detection scenarios ($\lambda_0=2$) gave RB of 3.8--8.6\% for SCR-$\alpha$ and 4.7--8.6\% for SCR-2. With low detections ($\lambda_0=1$), the RB increased to 6.0--51.5\% and 9.0--69.5\%, respectively. This is likely because the datasets were sparse and noisy, as both population density and detection rate were low in the least informative setting but there was a relatively high misidentification rate. As already discussed in \cite{kodi2024ghostbusting}, the normal SCR model had significant positive bias for $E[N]$ when misidentification existed, and the higher the identification error rate the higher the bias. Its RB ranged from 36.5\% to 206.2\% across settings with $\alpha<1$. For $\lambda_0$, SCR produced negatively biased estimates when the data had misidentifications, with RB from $-21.6$\% to $-63.6$\%. SCR-2 estimates were 6.7--28.4\% below the true value of $\lambda_0$, consistent with their actual target $\alpha\lambda_0$. For SCR-$\alpha$, RB in $\lambda_0$ was 2.0--9.6\% across settings with $\alpha<1$. All three methods produced very similar, nearly unbiased estimation results for $\sigma$ in all simulation settings, with RB within 2\%. This suggests that estimation of $\sigma$ in SCR models is insensitive to the type of identification errors discussed in this paper.

We further investigated the estimates of $E[N]$ from SCR-2 and SCR-$\alpha$. The estimates were very similar between the two methods in the high-detection scenarios. For $\alpha<1$, the estimates had correlations above 0.998 and mean absolute paired differences of 0.12--0.35 individuals. Under low-detection settings, the agreement was less consistent: correlations were 0.36--0.97 and mean absolute differences were 5.7--27.0 individuals. When $\alpha=1$, all singleton histories represented true individuals; SCR-$\alpha$ retained information from their total count and generally yields lower abundance estimates than SCR-2.

\begin{figure}
	\centering
	\includegraphics[width=\textwidth]{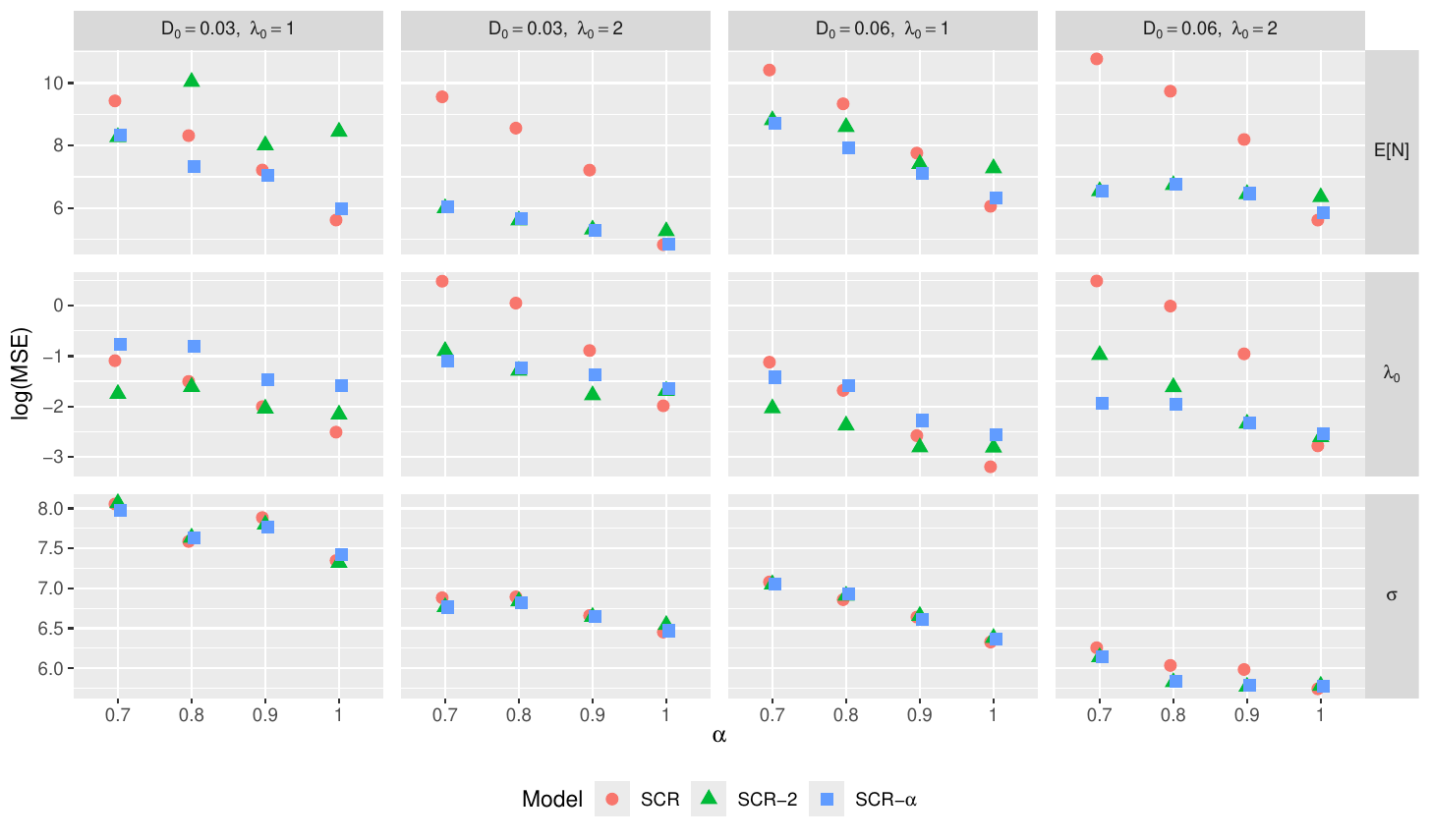}
	\caption{Dot plots of logMSE for $E[N]$, $\lambda_0$ and $\sigma$ from SCR, SCR-2 and SCR-$\alpha$ models. For each parameter setting ($D_0, \lambda_0, \alpha$) shown in the plot, $\sigma$ was fixed at 300 and 100 datasets were simulated.}
	\label{fig:logmse}
\end{figure}

Fig. \ref{fig:logmse} presents the results of logMSE for the estimates of $E[N], \lambda_0, $ and $\sigma$. For $E[N]$, the logMSE of SCR increased sharply as $\alpha$ declined, whereas those of SCR-$\alpha$ and SCR-2 remained substantially lower and were nearly coincident in the high-detection scenarios ($\lambda_0 = 2$). When $\alpha = 1$, i.e., there are no identification errors, the logMSE for SCR-$\alpha$ was lower because SCR-2 discarded genuine singleton data. The logMSE of SCR-$\alpha$ was also lower than that of SCR-2 in low-detection scenarios ($\lambda_0 = 1$) when $\alpha$ was relatively high ($\alpha \geq 0.8$). The difference became negligible when $\alpha = 0.7$. For $\lambda_0$, the logMSE of SCR was obviously higher than those of SCR-2 and SCR-$\alpha$ in high-detection scenarios with identification errors. In all other scenarios, the logMSE was similar across the three methods. Except for high-detection and high-density scenarios, the logMSE of SCR-2 was generally smaller than that of SCR-$\alpha$. The performance of the estimator for $\sigma$ was very close among the three methods.

\begin{figure}
	 \centering
	  \includegraphics[width=\textwidth]{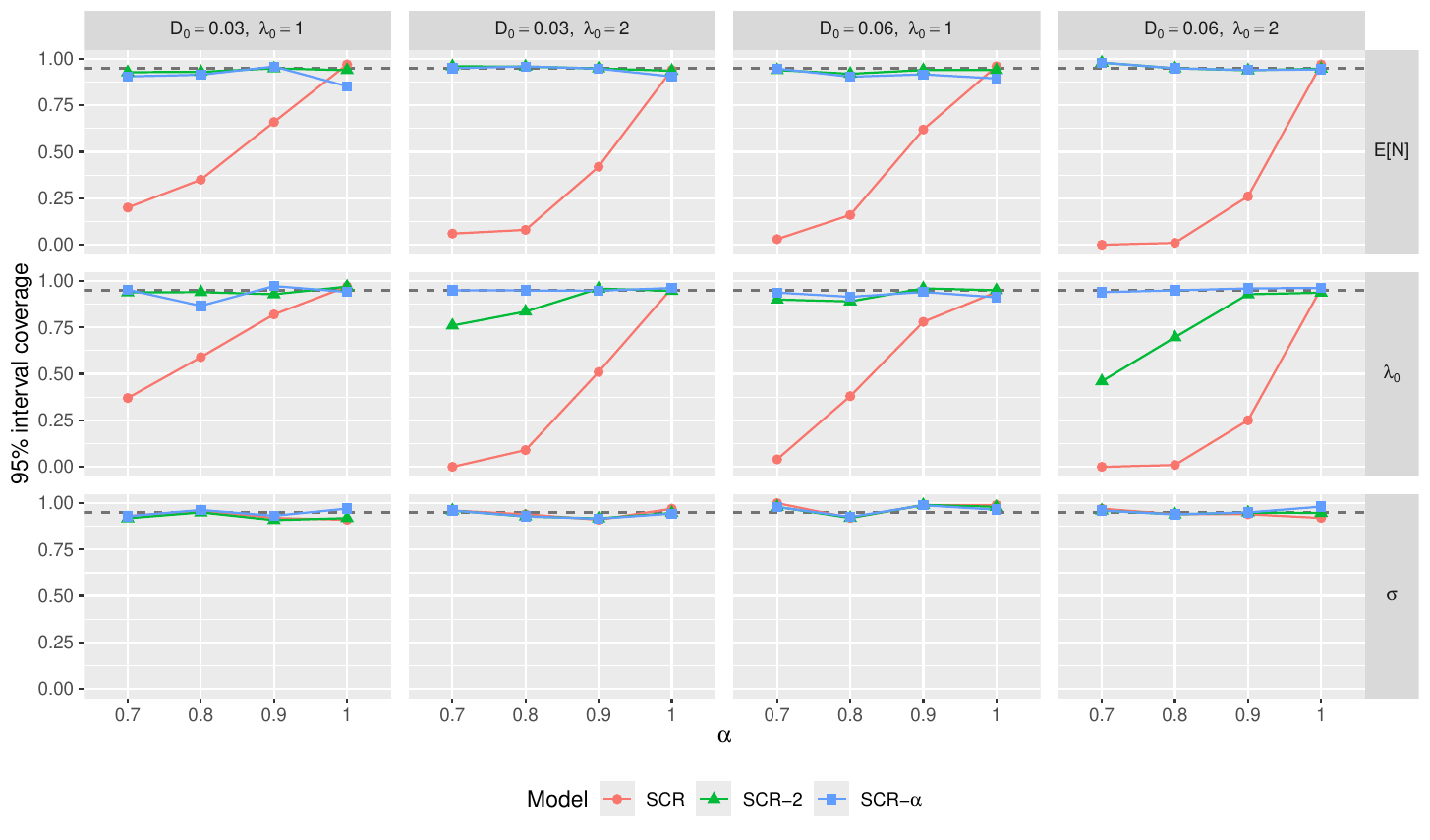}
	 \caption{ Coverage of nominal 95\% CIs for $E[N]$, $\lambda_0$ and $\sigma$. The horizontal dashed line marks 0.95. }
	  \label{fig:coverage}
 \end{figure}

Fig. \ref{fig:coverage} presents nominal 95\% CI coverage results. When $\alpha = 1$, the three methods produced very similar CI coverages for all three parameters. As expected, SCR had very poor CI coverages for $E[N]$ and $\lambda_0$ when $\alpha < 1$. For SCR-$\alpha$ with $\alpha<1$, CI coverage for abundance was 0.94--0.98 in high-detection settings and 0.90--0.96 in low-detection settings, while SCR-2 similarly had 0.94--0.98 and 0.92--0.95 respectively in the two settings. When $\alpha < 1$, the CI coverage for $\lambda_0$ was 0.87--0.97 under SCR-$\alpha$, while SCR-2 had 0.46--0.96. The under coverage of SCR-2 reflected the difference between $\lambda_0$ and $\alpha \lambda_0$ that is estimated by SCR-2. When estimating $\alpha \lambda_0$, the CI coverage of SCR-2 was 0.93--0.98 when $\alpha<1$. CI coverage for $\sigma$ was 0.91--1.00 and very similar across the three methods.

\begin{figure}
	 \centering
	  \includegraphics[width=\textwidth]{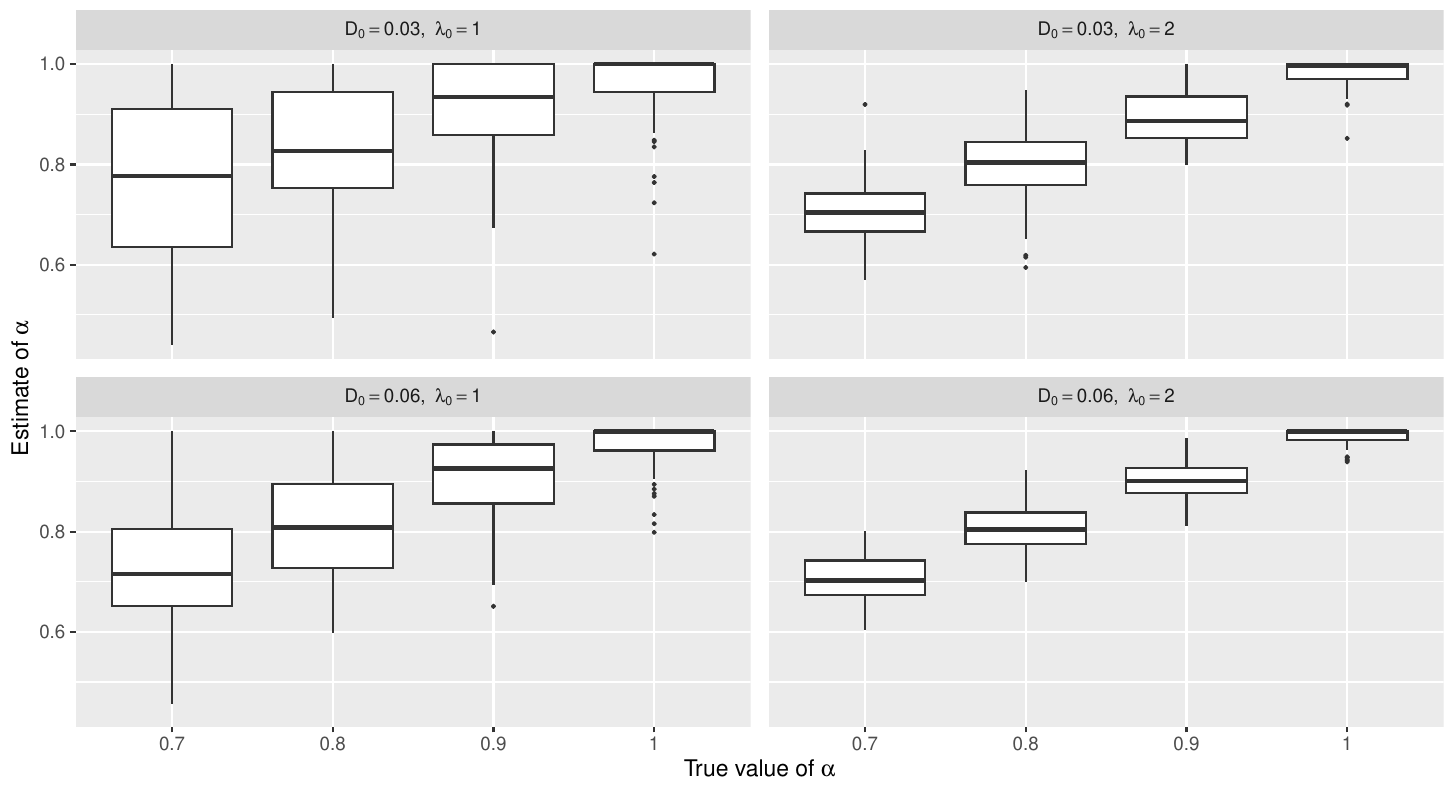}
	 \caption{Boxplots of estimates of $\alpha$ from the SCR-$\alpha$ model. For each parameter setting ($D_0, \lambda_0, \alpha$) shown in the plot, $\sigma$ was fixed at 300 and 100 datasets were simulated. The model was fitted using the total-singleton likelihood. }
	\label{fig:alpha}
\end{figure}

Fig. \ref{fig:alpha} shows the estimation results of $\alpha$ from the SCR-$\alpha$ model. When $\alpha < 1$, i.e., misidentification existed, the estimator of $\alpha$ was roughly unbiased in the high-detection settings, with RB at most 1.0\%, which reached 10.4\% in low-detection settings. When the true value of $\alpha$ was set to 1, the estimates were clustered around 1. It can also be seen that the precision of the estimator of $\alpha$ clearly depended on the amount of data collected. Either the value of $D_0$ or $\lambda_0$ increased, the variance of the estimator of $\alpha$ decreased. When the values $D_0$ and $\lambda_0$ were fixed, then the estimator of $\alpha$ was generally more precise when the true value of $\alpha$ was higher, i.e. lower misidentification rate.

 \begin{table}
	\centering
	\caption{Summary of estimation results for $\alpha$ under model SCR-$\alpha$. $\overline{\mathrm{SE}}$ denotes the mean model-based standard error. Cov. denotes the coverage of 95\% CIs. Dashes indicate that the Wald CI is not applicable at $\alpha=1$.}
	\begin{tabular}{rrrrrrr}
		\toprule
		$D_0$ & $\lambda_0$ & $\alpha$ & Mean & SD & $\overline{\mathrm{SE}}$ & Cov.\\
		\midrule
		0.03 & 1 & 1.0 & 0.963 & 0.070 & -- & --\\
		& & 0.9 & 0.910 & 0.097 & 0.130 & 0.932\\
		& & 0.8 & 0.833 & 0.130 & 0.146 & 0.951\\
		& & 0.7 & 0.773 & 0.169 & 0.188 & 0.976\\
		0.03 & 2 & 1.0 & 0.983 & 0.025 & -- & --\\
		& & 0.9 & 0.896 & 0.055 & 0.053 & 0.905\\
		& & 0.8 & 0.800 & 0.070 & 0.062 & 0.939\\
		& & 0.7 & 0.707 & 0.058 & 0.069 & 1.000\\
		0.06 & 1 & 1.0 & 0.974 & 0.043 & -- & --\\
		& & 0.9 & 0.908 & 0.084 & 0.081 & 0.881\\
		& & 0.8 & 0.815 & 0.109 & 0.102 & 0.894\\
		& & 0.7 & 0.733 & 0.118 & 0.123 & 0.969\\
		0.06 & 2 & 1.0 & 0.990 & 0.015 & -- & --\\
		& & 0.9 & 0.901 & 0.037 & 0.035 & 0.940\\
		& & 0.8 & 0.802 & 0.042 & 0.041 & 0.939\\
		& & 0.7 & 0.705 & 0.046 & 0.046 & 0.970\\
		\bottomrule
	\end{tabular}
	\label{table:alpha-simulation}
\end{table}

Table \ref{table:alpha-simulation} shows the empirical standard deviation (SD) of the point estimates of $\alpha$, mean model-based standard error (SE) and 95\% CI coverage for $\alpha$ based on the simulation study. With high detection rates and $\alpha<1$, the coverage was 0.91--1.00, compared with 0.88--0.98 in low-detection settings. Overall, the close match of the empirical SD and mean SE in all scenarios indicated that there was no substantial over- or under-estimation of uncertainty for the parameter. 

In the heterogeneity robustness simulation study, the estimates of $\alpha$ from SCR-$\alpha$ had a mean of 0.801 (empirical SD 0.066; mean SE 0.061) when individual $\alpha$ values were generated from a beta distribution with mean 0.8. The RB in $E[N]$ was 5.25\% for SCR-$\alpha$ and 5.49\% for SCR-2. The RB in $\lambda_0$ was 6.58\% for SCR-$\alpha$; the SCR-2 baseline estimate was 16.14\% below the generating $\lambda_0$. The RB in $\sigma$ was $-1.36$\% for SCR-$\alpha$ and $-1.12$\% for SCR-2. This suggested that the two methods seem to be robust to the violation of the constant-$\alpha$ assumption, although further investigation is needed. 

 \subsection{Real data example}

Table \ref{table1} presents the parameter estimation results of the two snow leopard datasets using SCR, SCR-2, and SCR-$\alpha$ models. SCR-$\alpha$ was fitted using both the full likelihood (\ref{eq:fullDetectorL}) and the reduced total-singleton likelihood (\ref{eq:fullL}); SCR and SCR-2 were included for comparison. For the Munkhkhairkhan dataset, $\alpha$ was estimated to be 0.935 (95\% CI 0.767, 0.985, using a logit-scale Wald CI) using the SCR-$\alpha$ model with the full likelihood, which means that each detection had a probability of 0.065 (95\% CI 0.015, 0.233) to generate a ghost individual in the detection data. For the Tost dataset, the corresponding full-likelihood estimate of $\alpha$ was 0.985 (95\% CI 0.948, 0.996), which means the identification error rate (0.015) was very low. This observation coincides with what \cite{kodi2024ghostbusting} expected, as Munkhkhairkhan was sampled for the first time while snow leopards in Tost had been followed across years with several collared individuals, leading to more accurate individual identification.

For both sites, the estimate of the expected number of individuals from SCR-$\alpha$ using the full likelihood was lower than SCR-2 and SCR, with a smaller model-based SE. These full-likelihood fits retained singleton locations, whereas the reduced-likelihood fits used the same total-singleton formulation as the simulations. The estimate of $\lambda_0$ from SCR-$\alpha$ (0.0136) was slightly higher than that from SCR-2 (0.0128) and SCR (0.0106) for the Munkhkhairkhan dataset. SCR-$\alpha$ also had slightly higher SE for the estimate of $\lambda_0$ compared to the other two methods. For the Tost dataset, given the very high estimate of $\alpha$, the estimation results of $\lambda_0$ of SCR-$\alpha$ were very close to those of the SCR-2 method. The estimation results of $\sigma$ were similar for SCR-2 and SCR-$\alpha$ for both sites.

 Including singleton locations had some effect on abundance estimation. In Tost, the three singleton histories occurred at traps that also recorded 4, 12, and 7 detections from multi-detection individuals. The full-likelihood analysis yielded $\widehat{E[N]}=21.00$ (SE 4.83), compared with 22.15 under both SCR-2 and SCR-$\alpha$ fitted using the reduced likelihood. In Munkhkhairkhan, only two of the eight singleton traps also recorded detections from multi-detection individuals; the full-likelihood estimate was 26.15 (SE 8.13), compared with 26.58 (SE 10.49) under SCR-2 and 26.76 (SE 10.70) under the reduced likelihood. The full likelihood thus uses the association between singleton locations and multi-detection histories that is absent from the reduced likelihood.

The reduced-likelihood estimates of $\alpha$ were 0.932 and 0.990 for Munkhkhairkhan and Tost, respectively, close to the full-likelihood estimates. The two likelihoods also gave similar estimates of $\lambda_0$ and $\sigma$. The full likelihood gave smaller model-based SEs for $E[N]$ and $\alpha$ at both sites, but did not uniformly reduce SEs for all parameters.

 \begin{table}[htbp]
	\centering
	\caption{Estimation results of the snow leopard datasets using SCR, SCR-2 and SCR-$\alpha$ methods. Point estimates of model parameters are shown together with their standard errors (SE) given in parentheses. The full SCR-$\alpha$ likelihood retains singleton locations, whereas the reduced likelihood uses the total singleton count. In the $\lambda_0$ rows, SCR-2 estimates $\alpha\lambda_0$.
 }
	\label{table1}
	\footnotesize
	\setlength{\tabcolsep}{4pt}
	\begin{tabular}{llrrrr}
		\toprule
		Data & Parameter & SCR & SCR-2 & \multicolumn{2}{c}{SCR-$\alpha$} \\
		\cmidrule(lr){5-6}
		& & & & Full & Reduced \\
		\midrule
		\multirow{4}{*}{Munkhkhairkhan} & $E[N]$ & 33.06 (8.76) & 26.58 (10.49) & 26.15 (8.13) & 26.76 (10.70)\\
		& $\lambda_0$ & 0.0106 (0.0024) & 0.0128 (0.0031) & 0.0136 (0.0033) & 0.0137 (0.0035)\\
		& $\sigma$ & 5491.21 (575.78) & 5758.48 (657.80)& 5675.75 (611.48) & 5755.77 (657.22)\\
		& $\alpha$ & - & - & 0.935 (0.0457) & 0.932 (0.0628)\\
		\midrule
		\multirow{4}{*}{Tost} & $E[N]$ & 23.99 (5.13) & 22.15 (5.11) & 21.00 (4.83) & 22.15 (5.11)\\
		& $\lambda_0$ & 0.0157 (0.0018) & 0.0170 (0.0020) & 0.0172 (0.0020) & 0.0171 (0.0020)\\
		& $\sigma$ & 7826.52 (431.34) & 7685.00 (421.49) & 7693.32 (423.80) & 7684.98 (421.48)\\
		& $\alpha$ & - & - & 0.985 (0.0097) & 0.990 (0.0100)\\
		\bottomrule
	\end{tabular}
\end{table}

\section{Discussion}

We developed a new SCR-$\alpha$ model for modelling splitting errors in SCR data, without needing to discard information in singleton capture histories, as adopted in previous research \citep[e.g.,][]{kodi2024ghostbusting,petersma2024ascr}. In the high-detection simulations using the total-singleton likelihood, the estimates of $E[N]$ from SCR-$\alpha$ and SCR-2 were similar; agreement was less consistent under low detection. SCR-$\alpha$ allows separate estimation of the baseline encounter rate parameter $\lambda_0$ and $\alpha$, whereas SCR-2 estimates their product. This is achieved by using the singleton capture histories. SCR-$\alpha$ provides a direct estimate of the identification error rate, which is not possible for SCR-2. The estimate makes it clearer when misidentification is a potential problem so that SCR-$\alpha$ or SCR-2 should be used instead of the normal SCR model to avoid misleading inferences.

 The total-singleton likelihood discards singleton locations and therefore does not use their spatial association with multi-detection histories. Retaining this information can affect abundance estimation, as illustrated by the snow leopard analyses, but increases computational cost. Neither SCR-$\alpha$ nor SCR-2 eliminated finite-sample abundance bias in sparse simulation settings.

 Due to the snow leopard case study, we developed SCR-$\alpha$ for count data in this paper. The derivation of the likelihood uses the conditional independence between the Poisson distributions after the thinning decomposition specified in (\ref{eq:thinPois}), while integrating jointly over activity centres shared by observed histories and ghosts. The model framework of SCR-$\alpha$ can be generalised to binary detection data cases. For a Bernoulli encounter, however, the correct and ghost indicators are mutually exclusive and are not conditionally independent. Thus the within-individual factorisation in \eqref{eq:thinPois} no longer applies, although independent marking of the population process by entire histories remains valid. In addition, the computation of the likelihood function will be more challenging. Research on this extension is ongoing, but is beyond the scope of this paper. SCR-2 avoids computation of the singleton component and can therefore be useful when estimation of the identification error rate is not required.

 Both SCR-2 and SCR-$\alpha$ build upon the assumption that identification errors do not repeat, i.e., one error yields one ghost individual capture history with a single detection. This assumption is reasonable in many scenarios using natural marks such as photo identification or genotyping, but may be questionable in other cases like physical tag reading \citep{bonner2016extending}. Repeated assignment to the same wrong identity can generate multi-detection ghosts, invalidating both the SCR-2 filtering argument and the singleton likelihood derived here. A future direction is to thoroughly investigate the robustness of the two methods, in particular SCR-$\alpha$, with respect to the misidentification mechanism. Another avenue of research is to investigate how other types of identification error as outlined in \cite{johansson2020iderrors} can be modelled properly. A potential direction is the latent multinomial framework of \cite{link2010latent}, for which one needs to propose feasible computational methods for model fitting.

\section*{Acknowledgement}

We thank Koustubh Sharma and Abinand Kodi for sharing the snow leopard datasets used in this paper, and all people who collected the data.

\bibliographystyle{apalike}
\bibliography{refs}

\clearpage
\appendix
\setcounter{equation}{0}
\renewcommand{\theequation}{\thesection.\arabic{equation}}
\renewcommand{\theHequation}{\thesection.\arabic{equation}}
\section{Calculation of singleton probabilities}
\label{app:singleton-coefficients}

\subsection{Detector-resolved singleton counts}
\label{app:detector-coefficients}

For the detector-resolved singleton probability in \eqref{eq:fullDetectorL}, combine the two PGFs for individuals with at most one correct detection, writing $C(\bm u)=G_0(\bm u)G_1(\bm u)=\exp\{F(\bm u)\}$. Let

\[
F(\bm u)=\sum_{\bm m\geq\bm0}f_{\bm m}\bm u^{\bm m},
\qquad
C(\bm u)=\sum_{\bm n\geq\bm0}c_{\bm n}\bm u^{\bm n},
\]
where $\bm u^{\bm m}=\prod_k u_k^{m_k}$. Each multi-index is a vector of counts in the $\kappa$ cells. The coefficients $f_{\bm m}$ are obtained by expanding the individual ghost PGF:

\[
H_{\bm s_i}(\bm u)=\sum_{\bm m\geq\bm0}h_{\bm m}(\bm s_i)\bm u^{\bm m},
\qquad
h_{\bm m}(\bm s_i)=e^{-B(\bm s_i)}
\prod_{k=1}^\kappa\frac{b_k(\bm s_i)^{m_k}}{m_k!},
\]
with $b_k(\bm s_i)=(1-\alpha)\lambda_{ik}(\bm s_i)$, $B(\bm s_i)=\sum_k b_k(\bm s_i)$, and the convention $0^0=1$. Write $\bm e_k$ for the vector with one in cell $k$ and zeros elsewhere, and set $h_{\bm m}=0$ if any entry of $\bm m$ is negative. Substituting this expansion into \eqref{eqn:pgf_Z_0} and \eqref{eqn:pgf_Z_1} gives

\begin{align*}
f_{\bm0}&=\int_{\bm X}D(\bm s_i)
\left[p_{i\cdot}^{(0)}(\bm s_i)h_{\bm0}(\bm s_i)
-p_{i\cdot}^{(\leq1)}(\bm s_i)\right]d\bm s_i,\\
f_{\bm m}&=\int_{\bm X}D(\bm s_i)
\left[p_{i\cdot}^{(0)}(\bm s_i)h_{\bm m}(\bm s_i)
+\sum_{k=1}^{\kappa}p_{i\cdot}^{(1k)}(\bm s_i)
h_{\bm m-\bm e_k}(\bm s_i)\right]d\bm s_i,
\quad\bm m\ne\bm0.
\end{align*}
Thus the unknown ACs are integrated out before the coefficient calculation. Nonnegativity of the series terms justifies interchanging the coefficient sums and spatial integration. The resulting model-specific coefficients $f_{\bm m}$ are inputs to the standard recurrence for the exponential of a multivariate Taylor series \citep[Sections~3.2--3.3, Eq.~(10)]{neidinger2013recurrences}. In the present notation, matching coefficients in $u_j\partial_j C=(u_j\partial_j F)C$ gives

\begin{equation}
c_{\bm0}=e^{f_{\bm0}},\qquad
c_{\bm n}=\frac{1}{n_j}
\sum_{\substack{\bm0\leq\bm m\leq\bm n\\m_j>0}}
m_j f_{\bm m}c_{\bm n-\bm m},
\qquad n_j>0.
\label{eq:exp-series-recurrence-multivariate}
\end{equation}
The inequalities are componentwise, and any $j$ with $n_j>0$ can be used. Every coefficient on the right has smaller total degree, so the array is computed in increasing total degree. These $c_{\bm n}$ are coefficients of $G_0G_1$, not yet of the full PGF $G_{\bm Z}$.

For the observed multi-detection individuals, the coefficient of $\bm u^{\bm m}$ in $R_i$ is

\[
r_{i,\bm m}=
\frac{\int_{\bm X}D(\bm s_i)p_{\bm y_i}(\bm s_i)h_{\bm m}(\bm s_i)\,d\bm s_i}
{\int_{\bm X}D(\bm s_i)p_{\bm y_i}(\bm s_i)\,d\bm s_i}.
\]
The individual series are combined by repeated multivariate Cauchy products \citep[Section~3.1, Eq.~(8)]{neidinger2013recurrences} to obtain $G_2(\bm u\mid\bm y^{(2)})=\sum_{\bm m\geq\bm0}r_{\bm m}\bm u^{\bm m}$. A final convolution with the coefficients of $C(\bm u)$ gives the required singleton probability:

\[
[\bm u^{\bm z}]G_{\bm Z}(\bm u\mid\bm y^{(2)})
=\sum_{\bm0\leq\bm n\leq\bm z}c_{\bm n}r_{\bm z-\bm n}.
\]
This sum includes every way that individuals with at most one correct detection and the observed multi-detection individuals can together produce $\bm z$. Substitution into \eqref{eq:fullDetectorL} gives the full likelihood. Only states $0\leq m_k\leq z_k$ are needed. Cells with $z_k=0$ are evaluated at $u_k=0$ and add no array dimension, but still affect the constant terms. The retained array therefore has $\prod_{k:z_k>0}(z_k+1)$ states.

\subsection{Total singleton count}
\label{app:total-coefficients}

To calculate the univariate coefficient, let $F(u)$ denote the exponent in \eqref{eq:totalPGF} and write $C(u)=e^{F(u)}$. These are the total-count counterparts of $F(\bm u)$ and $C(\bm u)$ in Appendix~\ref{app:detector-coefficients}. Write $F(u)=\sum_{m\geq0}f_mu^m$ and $C(u)=\sum_{n\geq0}c_nu^n$. Expanding $H_{\bm s_i,\cdot}(u)=e^{-B(\bm s_i)}\sum_{m\geq0}B(\bm s_i)^mu^m/m!$ gives

\begin{align*}
f_0=F(0)
&=\int_{\bm X}D(\bm s_i)
\left[e^{-B(\bm s_i)}p_{i\cdot}^{(0)}(\bm s_i)
-p_{i\cdot}^{(\leq1)}(\bm s_i)\right]d\bm s_i,\\
f_m
&=\int_{\bm X}D(\bm s_i)e^{-B(\bm s_i)}
\left[p_{i\cdot}^{(0)}(\bm s_i)\frac{B(\bm s_i)^m}{m!}
+p_{i\cdot}^{(1)}(\bm s_i)\frac{B(\bm s_i)^{m-1}}{(m-1)!}\right]d\bm s_i,\quad m\geq1.
\end{align*}
The integrals are evaluated over the AC mesh. Given these model-specific coefficients, the coefficients of $C=e^F$ are obtained using the standard univariate exponential-series recurrence \citep[Section~2.3, Eq.~(7)]{neidinger2013recurrences}. This is the univariate form of \eqref{eq:exp-series-recurrence-multivariate}: matching coefficients in $uC'(u)=[uF'(u)]C(u)$ gives $nc_n=\sum_{m=1}^n mf_mc_{n-m}$, and hence

\begin{equation}
c_0=e^{f_0},\qquad
c_n=\frac{1}{n}\sum_{m=1}^n mf_mc_{n-m},\quad n\geq1.
\label{eq:exp-series-recurrence}
\end{equation}
Starting from $c_0$, we compute $c_1,c_2,\ldots,c_{z_\cdot}$ successively. As in the multivariate case, these coefficients describe only individuals with at most one correct detection. The coefficients of each observed individual's total-ghost PGF are obtained by averaging the Poisson probabilities $e^{-B(\bm s_i)}B(\bm s_i)^m/m!$ over its conditional AC density. Combining these series by ordinary Cauchy products \citep[Section~2.1, Eq.~(3)]{neidinger2013recurrences} gives $G_2((u,\ldots,u)\mid\bm y^{(2)})=\sum_{m\geq0}r_mu^m$. A final convolution gives

\[
[u^{z_\cdot}]G_{Z_\cdot}(u\mid\bm y^{(2)})
=\sum_{m=0}^{z_\cdot}c_mr_{z_\cdot-m}.
\]
Only degrees through $z_\cdot$ are retained, because higher powers cannot contribute to this coefficient. The resulting one-dimensional arrays have $z_\cdot+1$ entries, rather than the multivariate product of cell-specific state counts.

\end{document}